\documentclass[10pt]{article}
\usepackage[T1]{fontenc}
\usepackage[a4paper, margin=1in]{geometry}
\usepackage{setspace}
\usepackage{amsmath}
\usepackage{authblk}
\usepackage{hyperref}
\usepackage{xurl}
\usepackage{enumitem}
\usepackage{titlesec}
\usepackage{parskip}
\usepackage[numbers]{natbib}
\usepackage{graphicx}
\usepackage{xcolor}
\usepackage{subcaption}
\usepackage{booktabs}

\title{High-Resolution Mapping of Connectivity Coldspots Reveals Barriers to Global Early Warning Systems}

\author[1$\dagger$]{Caleb Robinson}
\author[3]{Paul Hamilton}
\author[1]{Tammy Glazer}
\author[1]{Akram Zaytar}
\author[1]{Gilles Quentin Hacheme}
\author[1]{Amit Misra}
\author[2]{Ryan Barber}
\author[3]{Vanessa Gray}
\author[3]{Rosie McDonald}
\author[3]{Cosmas Zavazava}
\author[3]{Doreen Bogdan-Martin}
\author[1]{Kevin White}
\author[1]{Will Fein}
\author[2]{Simon Hay}
\author[4]{Andrew Zolli}
\author[2]{Christopher Murray}
\author[1]{Juan M. Lavista Ferres}

\affil[1]{\small Microsoft AI for Good Research Lab, One Microsoft Way, Redmond, WA 98052, USA}
\affil[2]{\small Institute for Health Metrics and Evaluation, 3980 15th Ave. NE, Seattle, WA 98195, USA}
\affil[3]{\small International Telecommunication Union, Place des Nations, 1211 Geneva, Switzerland}
\affil[4]{\small Planet Labs PBC, San Francisco, CA, USA}

\affil[$\dagger$]{\small \texttt{caleb.robinson@microsoft.com}}
\date{}

\begin{document}

\maketitle

\begin{abstract}
Early warning systems can save lives and reduce disaster damage, but their reach is often restricted by a lack of network coverage, particularly for the most vulnerable. Existing coverage assessments rely on national statistics that cannot convey critical subnational variations, making targeted infrastructure investment difficult. We develop the first high-resolution (100\,m) maps of connectivity coldspots --- areas with people living beyond the reach of all fixed broadband and cellular (2G/3G/4G/5G) network coverage --- for 50 economies prioritized by the UN's Early Warnings for All initiative. At four times the resolution of existing gridded population datasets, our approach combines AI-based population estimation from satellite imagery with spatially explicit fixed and mobile coverage data to identify populations that cannot connect to digital networks regardless of device ownership or subscription. Across these 50 economies, we find at least 12.9 million people remain beyond the reach of fixed and mobile networks --- a lower bound, as coverage maps may overstate actual signal availability. This is substantially lower than the 35.1 million inferred from national statistics, indicating that the remaining coverage gap is more precisely defined and potentially more solvable than national estimates suggest. Furthermore, 55\% of people beyond coverage reside within 5\,km of existing networks, suggesting that targeted optimizations and extensions could bring millions within reach at relatively low cost. In Madagascar, we use a constrained optimization approach to show that 100 strategically placed sites could bring 60\% of the population beyond coverage within reach of cellular networks. Our maps and optimization framework provide actionable intelligence to guide infrastructure investment and enhance early warning system reach for high-risk communities.
\end{abstract}

\section*{Main}

Early warning systems (EWS) are critical for mitigating disaster impacts and are capable of saving lives and reducing damage by up to 30\%, but their effectiveness hinges on reaching vulnerable populations. Digital connectivity provides critical communication channels to reach people with alerts through fixed and mobile networks~\cite{wmo2023earlywarnings}. Yet an estimated 173 million people worldwide in 2024 remain beyond the reach of fixed and mobile networks --- including 2G, 3G, 4G, and 5G cellular as well as fixed broadband --- and are unable to receive geo-targeted alerts and other digital services that support economic inclusion, public health, and climate resilience~\cite{itu_datahub, itu2024connectivity}. We focus on cellular and fixed broadband connectivity because these are the networks capable of delivering near-instant, geo-targeted communications. Both cell-broadcast and location based SMS have a wide reach and deliver effective and inclusive alerts to people at risk but require functional digital networks. A key barrier to closing the alerting gap is that existing coverage assessments rely on country-level statistics, often unable to provide critical information about local coverage gaps and locations where targeted solutions or investments need to be applied.

To address this challenge, we produce the first high-resolution (100\,m) maps of connectivity coldspots --- areas without network coverage --- across 50 economies. Many of these economies have been prioritized by the UN's Early Warnings for All initiative~\cite{UNDRR2023EW4All}. By integrating AI-derived population estimates from satellite imagery --- validated against census data with $R^2 > 0.9$ at subnational scales (Supplementary Figure \ref{fig:ewa_fit_scatter}) --- with detailed coverage and connectivity data from the ITU Disaster Connectivity Map~\cite{itu_dcm}, our bottom-up approach reveals that approximately 12.9 million people (1.7\% of the total population in these economies) remain beyond fixed and mobile network coverage. This is substantially fewer than the 35.1 million estimated by applying ITU country-level uncovered-population percentages to national population totals, though our bottom-up estimate should be considered a lower bound as coverage maps can overstate actual signal availability. Crucially, 55\% of individuals living in coldspots are within just 5\,km of existing network coverage, suggesting that targeted, low-cost infrastructure optimization and extensions could rapidly bring millions within reach and close the last-mile gap. For example, constrained optimization in Madagascar shows that 100 strategically placed sites could bring 60\% of the country's population beyond coverage within reach of cellular networks. To illustrate these findings, we present a focused case study in Madagascar, a country where network coverage gaps intersect with high exposure to severe tropical storms.
\section*{Mapping Connectivity Coldspots}

\begin{figure}[h]
    \centering
    \includegraphics[width=1\linewidth]{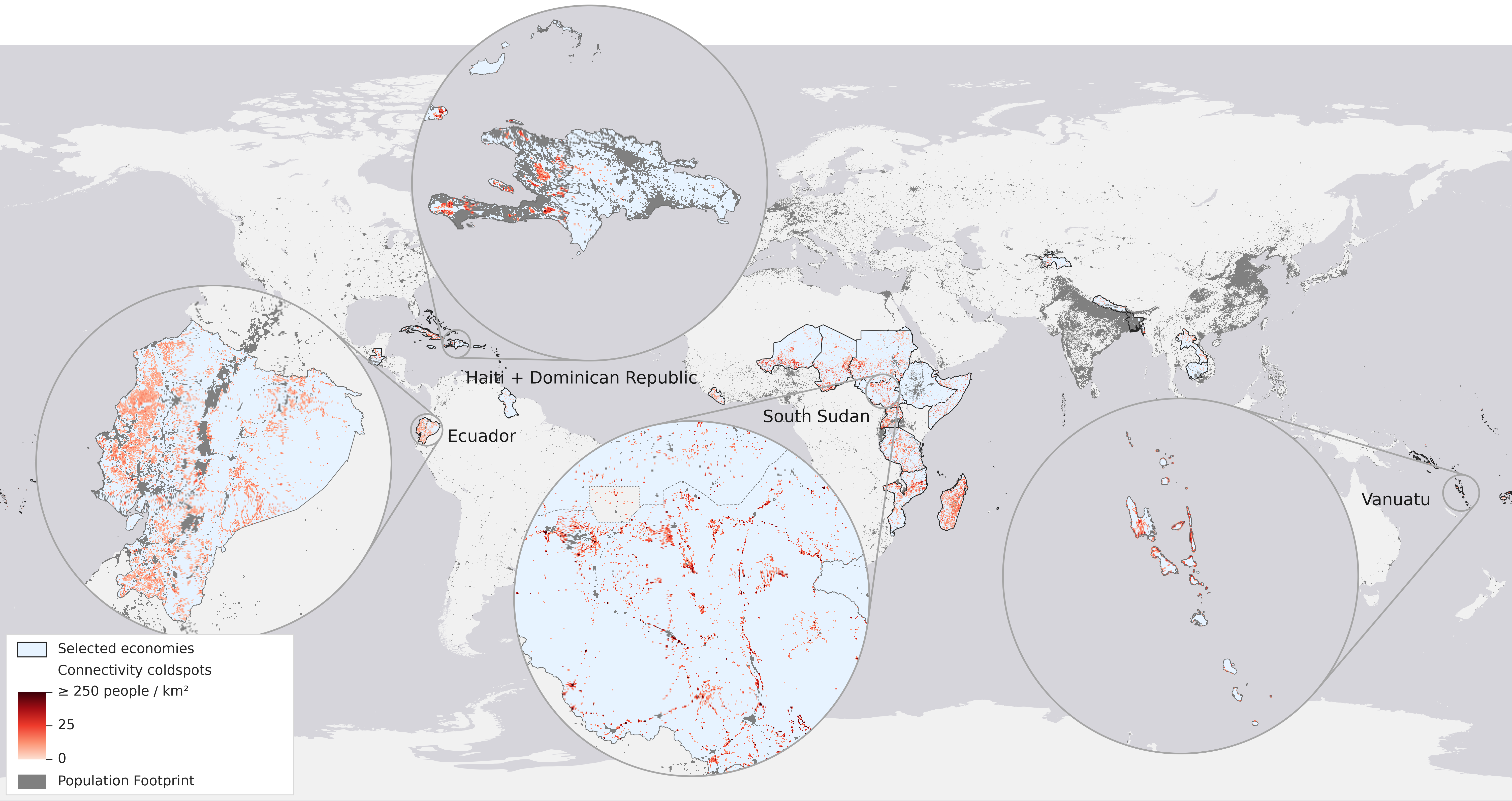}
    \caption{Population footprints (dark gray) and connectivity coldspots (red, shaded by population density) across the 50 selected economies (blue). We find that 12.9 million people are beyond the reach of digital networks across these 50 economies. Inset maps illustrate the diversity in both scale and spatial distribution of coverage gaps across economies. The designations employed and the presentation of the material in this publication do not imply the expression of any opinion whatsoever on the part of ITU concerning the legal status of any country, territory, city or area or of its authorities, or concerning the delimitation of its frontiers or boundaries. Dotted and dashed lines on maps represent approximate border lines for which there may not yet be full agreement.}
    \label{fig:global_map}
\end{figure}

Our high-resolution analysis across 50 economies reveals substantial variation in both the scale and spatial distribution of connectivity coldspots (Figure \ref{fig:global_map}). The 12.9 million people living beyond cellular coverage are unevenly distributed across economies, with the largest absolute numbers found in Madagascar (2.2 million), Niger (1.6 million), Chad (1.6 million), Mozambique (1.4 million) and Sudan (1.4 million), while the highest proportions of populations beyond coverage are in Vanuatu (22\%), Solomon Islands (12\%), South Sudan (9\%), Kiribati (8\%), and Chad (8\%).

Critically, the spatial patterns of these connectivity coldspots challenge assumptions about coverage gaps. Rather than being concentrated in remote interior regions, we find that the majority of connectivity coldspots are in close proximity to existing network infrastructure. We use a 5\,km threshold as a heuristic distance to distinguish near-edge populations from more remote ones, reflecting the order-of-magnitude scale at which incremental coverage extensions transition to requiring new infrastructure.  Across all 50 economies, 55\% of people beyond the reach of digital networks reside within 5\,km of network coverage, with notable variation between economies (Supplementary Table \ref{tab:connectivity_summary}). This finding is robust to the choice of threshold: 37\% of people beyond coverage live within 2\,km of network coverage and 72\% within 10\,km (Supplementary Figure \ref{fig:distance_tiers}). In smaller island nations like Comoros and Samoa, nearly all people beyond coverage are within 5\,km of existing network coverage --- unsurprising given the economies' limited geographic extent. More notably, we see a similar pattern in some larger countries like Haiti (100\%), Ecuador (94\%), and Guatemala (95\%), suggesting that addressing coverage gaps in these countries can largely be done by extending existing cellular networks.

However, some economies present more challenging coverage and connectivity landscapes. Fiji, Tonga, and Vanuatu are all archipelagoes where less than 30\% of the population beyond the reach of digital networks reside within the 5\,km threshold. Extending coverage to these populations would usually require reaching entirely uncovered islands. Other countries such as Sudan and South Sudan also have dispersed populations beyond the reach of digital networks, with over two thirds of these living farther than 5\,km from covered areas.

At the other extreme, we define populations living more than 30\,km from any existing coverage as ``deep remote'' --- beyond the practical limit for cell-to-cell backhaul relay. Across the 50 economies, 8\% of people beyond coverage are deep remote. In absolute terms, 70\% of this group lives in South Sudan, Chad and Niger, while deep-remote populations make up more than half of the population beyond coverage in the archipelagos of Kiribati, Tonga and Vanuatu (Supplementary Figure \ref{fig:distance_tiers}). Extending coverage to these populations requires fundamentally different and more costly solutions, including microwave or satellite-based backhaul, rather than incremental network extensions. The investment and policy strategies for bridging coverage gaps thus differ substantially across these distance categories.

To illustrate how these proximity patterns can inform both connectivity planning and disaster preparedness, we examine Madagascar in detail -- a country where connectivity coldspots intersect significantly with cyclone exposure.
\section*{Case Study: Madagascar}

Madagascar exemplifies the dual threat faced by many nations in the climate-vulnerable developing world: high exposure to climate hazards and critical gaps in communication infrastructure. Our analysis finds that approximately 2.2~million people in Madagascar (6.8\% of the population) live without network coverage. This vulnerability is magnified by storm exposure. Using historical storm track data from the IBTrACS dataset (1980--present)~\cite{knapp2010international}, we find that 58\% of these individuals (1.3 million people) live in regions that are regularly exposed to a significant cyclone (i.e. cyclones with sustained wind speeds greater than 62 knots at a frequency of more than one every four years). In other words, roughly 4\% of the country lacks network coverage while living in a location struck by a Category 1 storm every four years on average.

\begin{figure}[th]
    \centering
    \includegraphics[height=5.5cm]{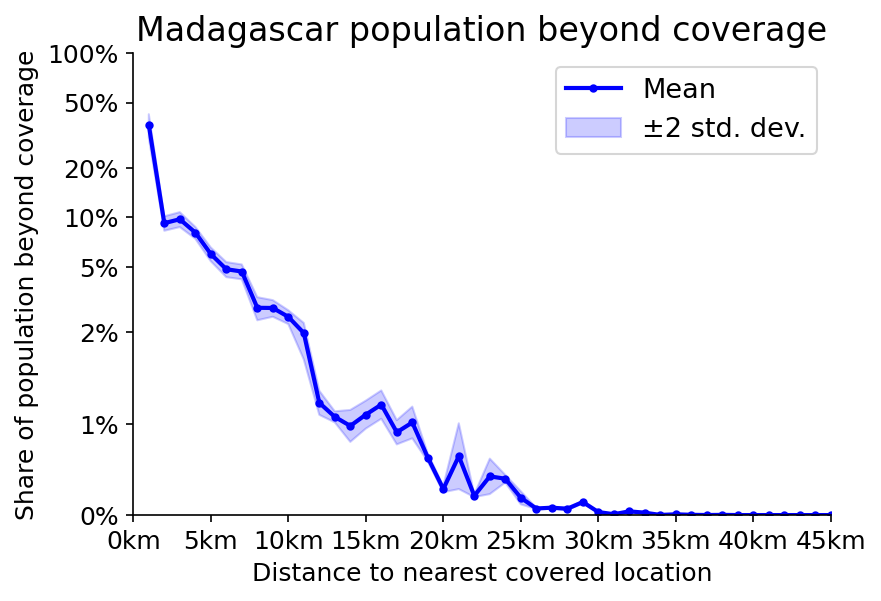}
    \includegraphics[height=5.5cm]{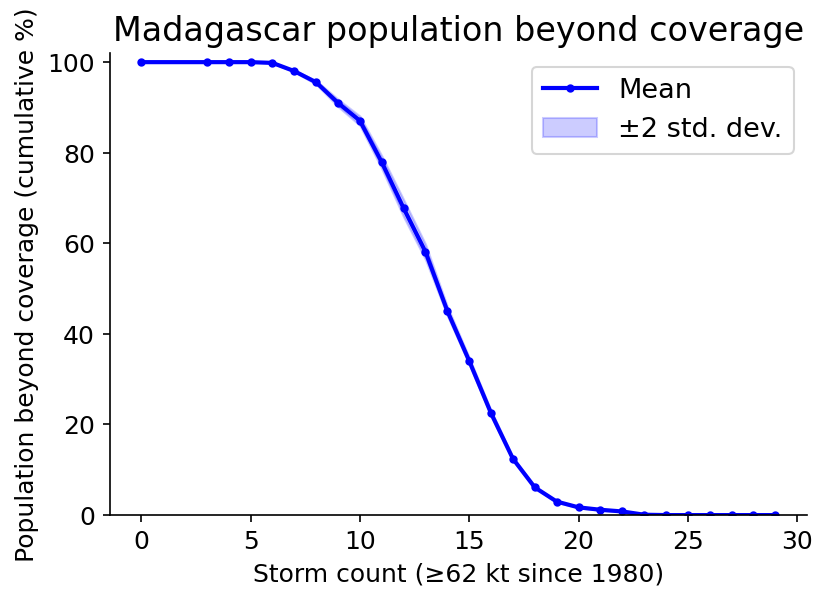}
    \caption{(\textbf{Left}) Share of the population beyond coverage in Madagascar at different distances from the nearest covered location, in 1\,km bins. 70\% of the population beyond coverage is within 5\,km of the nearest covered location. (\textbf{Right}) Cumulative share of the population beyond coverage in Madagascar living in locations that have experienced at least a given number of storms with sustained winds of at least 62 knots (Category 1 or greater) since 1980. In both panels, the line shows the mean and the shaded band $\pm2$ standard deviations across the coverage layer and 14 spatially buffered variants of its coverage boundary (see Methods). Cellular coverage prediction methodology is described in the Coverage and Connectivity subsection of Methods.}
    \label{fig:madagascar_distance_distribution}
\end{figure}

\begin{figure}[th]
    \centering
    \includegraphics[width=\linewidth]{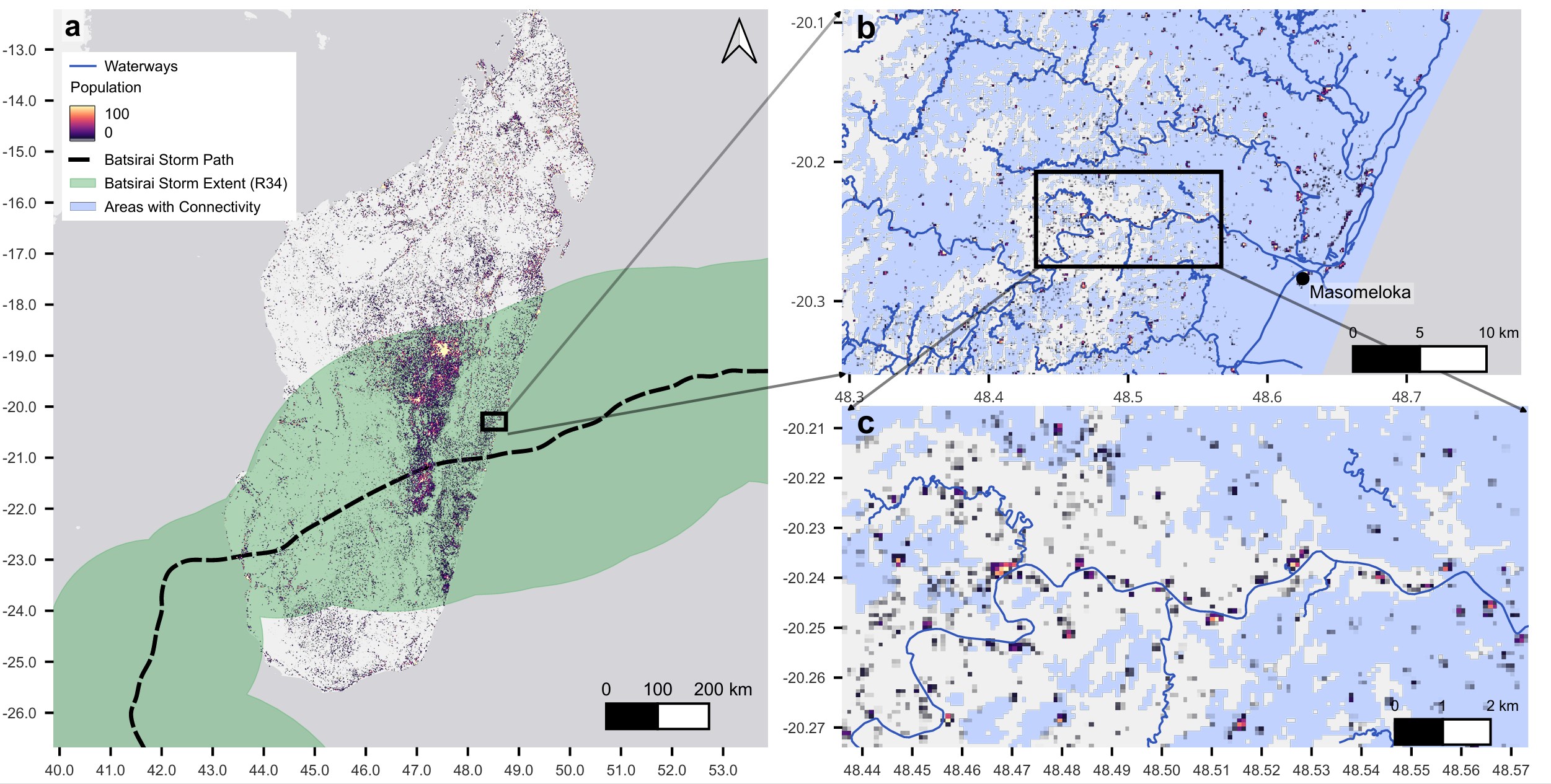}
    \caption{\textbf{(a)} The track and extent of cyclone-level speeds (R34, representing speeds of 34 knots or more) for Cyclone Batsirai (Feb 2022), overlaid on our gridded population of Madagascar. The callout box indicates the area near Masomeloka on the hard-hit east coast. \textbf{(b)} Detailed view of this area, with blue areas denoting areas with mobile or fixed coverage and white areas denoting no coverage. \textbf{(c)} A micro-level view of settlements beyond coverage upstream of Masomeloka, denoted by any populations on the white (no coverage) background. The approximately 2,800 people in these settlements live just 2\,km from the network's edge, highlighting a critical and highly solvable gap in the reach of early warning systems.}
    \label{fig:basitrai}
\end{figure}

This dual risk was demonstrated in February 2022 when Cyclone Batsirai, a Category 4 storm, caused extensive damage on the eastern coast. To understand the role of digital connectivity in such an event, we examined the hard-hit Mananjary district to explore the interplay between network infrastructure and disaster impact at a micro-level. This district was near the epicenter of the storm as it made landfall (Figure \ref{fig:basitrai}a).

Within the Mananjary district, the experience of the coastal village of Masomeloka illustrates these risks. On-the-ground reports from Doctors Without Borders confirmed severe damage to its health center, pharmacy, and local food sources after the cyclone~\cite{msf2022batsirai}. While the main village of Masomeloka has network coverage, our data reveals a critical, hidden vulnerability: approximately 2,800 people live in smaller settlements just upstream, beyond the reach of mobile networks yet within only 1--2\,km of existing coverage (Figure \ref{fig:basitrai}c).

Impact reports for these isolated settlements are absent from official damage assessments. Given the devastation in the more accessible main village, these settlements likely experienced comparable or greater impacts. This highlights a systematic gap in disaster response: the communities most isolated by the digital divide are often unable to receive digital warnings or call for help, and are subsequently excluded from post-disaster damage assessments. 

However, our data also points to a tangible solution. Our data shows that 47\% of Madagascar's entire population beyond the reach of digital networks resides within just 2\,km of a network signal, and 70\% are within 5\,km (Figure \ref{fig:madagascar_distance_distribution}), suggesting that bridging this gap is highly feasible. For these vulnerable settlements, this could be achieved with modest extensions, such as optimizing an existing cell site's frequency, power or antenna height, or installing a low-cost repeater. 

Given these gaps, and to demonstrate how high-resolution gridded population and coverage data can translate directly into actionable policy recommendations, we solve a constrained cell site placement optimization problem on the 100\,m population and coverage rasters. Concretely, we seek to place a limited number \(n\) of new sites so as to maximize the newly-covered (previously beyond the reach of digital networks) population within a fixed service radius under siting constraints. This formulation corresponds to the classical \emph{Maximal Covering Location Problem} (MCLP)~\cite{church1974maximal}.

\begin{figure}
    \centering
    \includegraphics[width=0.75\linewidth]{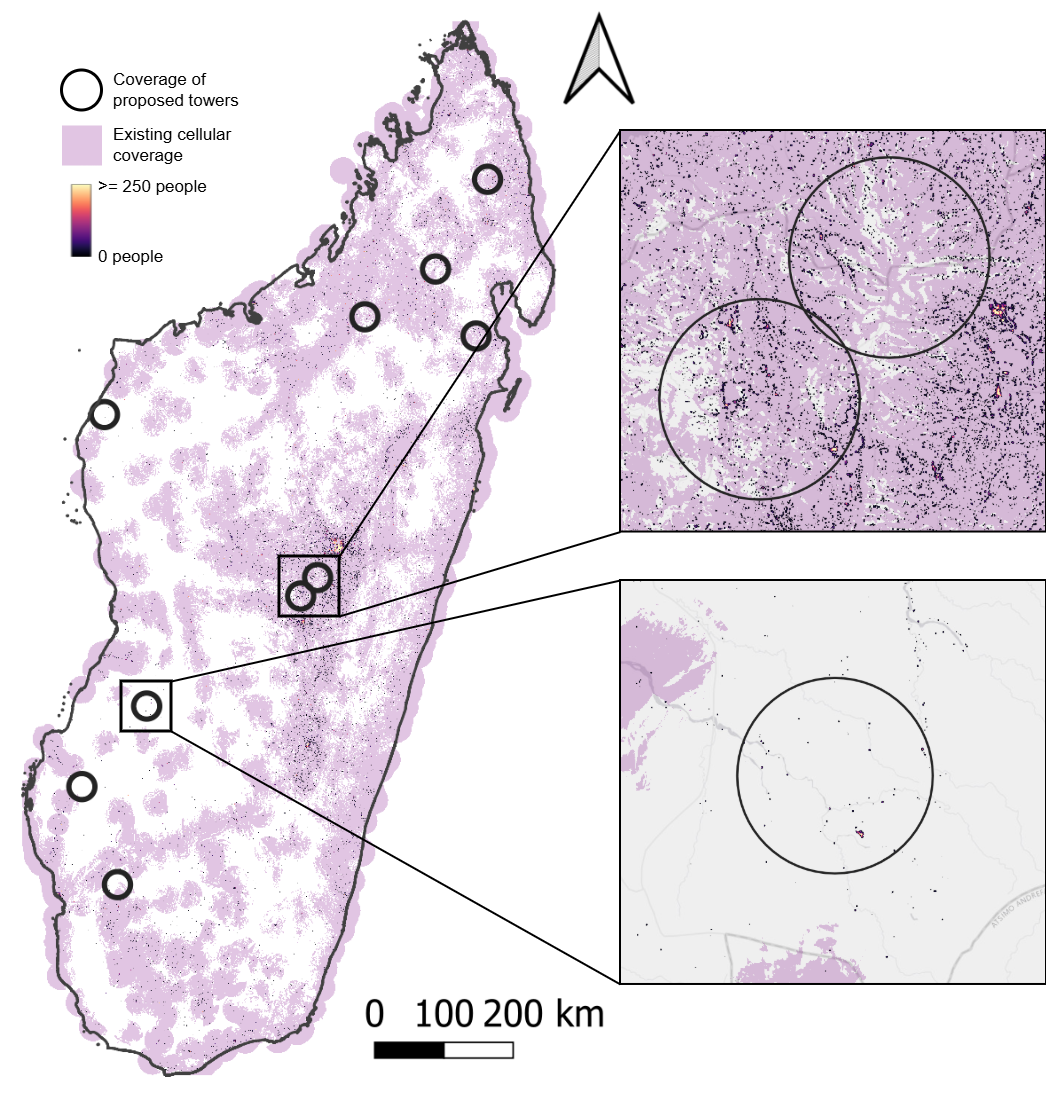}
    \caption{The first 10 new sites selected by the greedy solution to the Maximal Covering Location Problem in Madagascar, with an assumed coverage radius of $K=20\,\mathrm{km}$ (corresponding to the assumed 2G coverage radius). Because the greedy algorithm selects sites one at a time, these are the first 10 sites of the 100-site plan described in the text.}
    \label{fig:coverage}
\end{figure}

Under a service radius of $K=20\,\mathrm{km}$ and a budget of $n=100$ new sites, the optimized placement plan reaches 60.2\% of Madagascar's population currently beyond coverage. Figure \ref{fig:coverage} maps the first 10 sites selected. The gains exhibit strong diminishing returns: the first 25 sites cover 24.2\% of the population beyond coverage, while an additional 75 sites increase this to 60.2\%. Importantly, the selected sites concentrate near the existing coverage frontier and along corridors of settlement density, aligning with the intuition that ``infill'' extensions can bring many people within coverage with relatively short network expansion. We report the full cumulative coverage curves (share of the population beyond coverage reached vs.\ number of sites) for service radii of 10, 15 and 20\,km in Supplementary Figure \ref{fig:greedy_coverage}.

\section*{Discussion}
Despite rapid global network expansion, approximately 173 million people in 2024 remain beyond mobile coverage~\cite{itu2024connectivity}, posing a serious barrier to both disaster resilience and equitable development. Our study provides the geographic insight needed to support and guide economies for targeted network extensions, alternative early warning strategies, and inclusive digital services by mapping exactly where populations beyond the reach of digital networks live.

Our approach advances beyond traditional country-level coverage metrics by producing high-resolution, spatially explicit estimates of populations in connectivity coldspots. By overlaying fine-grained population and coverage maps, we enable the identification of connectivity coldspots at the level of individual communities --- allowing governments and international organizations to target interventions with far greater precision. For example, our finding that 70\% of Madagascar's population beyond coverage lives within 5\,km of existing infrastructure suggests that modest infill could significantly improve disaster resilience. This level of actionable guidance is simply not possible from country-level percentages alone.

Overlaying coverage and connectivity data with hazard exposure --- the spatial distribution of populations subject to the frequency and intensity of natural hazards --- opens new avenues for targeted climate resilience. While prior studies highlight the importance of communication infrastructure, our work quantifies where lack of coverage and hazard risk intersect --- providing a basis for prioritization. For instance, 4\% of Madagascar's total population reside in areas that lack network coverage \textit{and} are highly cyclone-exposed. This means that while they are highly exposed to hazard risks, they are effectively cut off from digital early warnings. Addressing this situation requires either improved infrastructure to expand digital coverage, or robust alternative warning methods. More broadly, this framework can be applied to any hazard, such as floods or wildfires, to help identify high-risk communities beyond coverage globally and to inform climate adaptation strategies.

The constrained optimization framework we demonstrate in Madagascar represents a particularly actionable contribution. By solving the MCLP on the same high-resolution rasters used for mapping, we translate spatial analysis directly into site-placement recommendations. Extending this framework to all 50 economies is a natural next step and would provide each country with a prioritized list of locations where new infrastructure investments would yield the greatest population coverage and disaster risk reduction gains. We leave this extension, along with the incorporation of more realistic siting constraints (terrain, backhaul, cost), to future work.

Beyond disaster preparedness, digital connectivity underpins access to education, healthcare, finance, and economic opportunity. The communities in connectivity coldspots identified in our study are currently excluded from these benefits, deepening the digital divide. By revealing the geography of digital exclusion, our maps are designed to support country-level decision-making and are intended to be validated and refined in collaboration with national authorities and regulatory bodies. This ensures that the resulting insights reflect local realities and can be directly translated into actionable policy. In doing so, our analysis supports more inclusive policy-making beyond disaster risk reduction strategies, and allows targeted investments --- such as community networks, satellite internet, or subsidized mobile expansion --- to reach the areas that need them most. Our approach can also be replicated and updated as new data become available, offering a dynamic tool for tracking progress toward universal access and assessing the impact of connectivity interventions over time.

We acknowledge that our study has limitations. First, it relies on the accuracy of the input datasets. Mobile coverage maps provided by regulators or operators may overestimate or underestimate actual signal availability on the ground, due to factors like terrain effects or outdated information. A zone of uncertain coverage inevitably exists at coverage boundaries, where spatial buffering sensitivity affects classification. To mitigate this, we incorporated multiple data sources, including cell site locations, new operator coverage maps, and crowd-sourced connectivity measurements, while also validating our country-level estimates against official statistics, but some local errors might persist. Second, our classification is binary and based solely on network coverage --- it identifies populations that lack infrastructure, not those who are facing other usage barriers. Even within covered areas, barriers such as device affordability, subscription costs, and digital literacy prevent many people from actually using mobile or fixed services~\cite{itu2024connectivity}. Therefore, our maps identify those who lack even the possibility to connect (because no network is present), which is a foundational gap to address, though not the only barrier to digital inclusion. Third, the MCLP optimization assumes idealized disk coverage; realistic deployment must account for terrain, RF propagation, antenna specifications, spectrum availability, interference, and backhaul infrastructure. The optimization outputs should therefore be interpreted as planning-level indicators rather than deployment blueprints. Lastly, our hazard overlap analysis in Madagascar is illustrative; more sophisticated modeling of hazard exposure (for instance, considering wind field extents rather than just storm track counts) could refine the estimates of how many people beyond coverage are at risk. We leave such refinements for future work.

In conclusion, this work provides a high-resolution view of connectivity coldspots that informs policy makers and enables direct action. By combining advances in gridded population mapping with detailed telecommunications data, we provide the insights needed to accelerate and target efforts to close the coverage gap. For the UN's Early Warnings for All initiative to succeed, alerts must be disseminated and communicated to reach everyone; our findings help pinpoint exactly where the remaining challenges lie, ensuring that even the most remote or marginalized populations are included in our connected future.

\clearpage

\section*{Methods}
We identify populations in connectivity coldspots by combining high-resolution population estimates with detailed coverage and connectivity maps. Our population estimates are generated by first inferring building density and height from satellite imagery using deep learning models, and then dasymetrically disaggregating national population counts in proportion to estimated residential building volume. We overlay these population grids with a composite coverage layer derived from numerous fixed and mobile data sources. Finally, we analyze the proximity of populations beyond coverage to existing networks and validate our overall methodology against country-level statistics from the ITU.

\subsection*{Building Density Estimation}

To generate high-resolution population estimates, we first infer \textit{building density} and \textit{building height} from satellite imagery. We define building density as the fraction of ground area covered by permanent or semi-permanent structures and building height as the average height of structures over the same area. These layers provide a strong, globally available signal for where people live and are a standard ingredient in bottom-up population mapping and dasymetric redistribution approaches~\cite{stevensDisaggregatingCensusData2015, tatemWorldPopOpenData2017}.

Specifically, we use TEMPO~\cite{glazer2025tempo} to estimate building density and height from quarterly PlanetScope visual basemaps~\cite{planet2023imagery}. These basemaps are global, color-corrected, orthorectified RGB mosaics created by compositing the best-available daily PlanetScope imagery over a three-month period. TEMPO produces gridded building density and height estimates over $8 \times 8$ pixel blocks, yielding outputs at $\approx$37.6\,m $\times$ 37.6\,m spatial resolution with a quarterly cadence. We briefly summarize the label generation, training, and post-processing methods from~\cite{glazer2025tempo} below.

\paragraph{Weak-label generation.}
We derive weakly supervised labels from the Google Open Buildings 2.5D product (``Google 2.5D'')~\cite{google_buildings, sirko2023high}, which provides annual building presence (fractional counts) and height estimates from 2016--2023 across most of Africa, South and Southeast Asia, Latin America, and the Caribbean. We select this dataset because it offers time-resolved building signals suitable for training a temporal model.

We align Google 2.5D with TEMPO’s prediction scale by aggregating and downsampling the native rasters to a $\sim$37.6\,m $\times$ 37.6\,m grid using \textit{average} resampling, ensuring each pixel represents mean building density and height over its footprint. We then pair these labels with corresponding PlanetScope quarterly basemap imagery.

The resulting density labels lie in $[0,1]$ (0 = no buildings, 1 = fully occupied). For height, we normalize values to $[0,1]$ by mapping 0--100\,m to 0--1 and clipping outliers. In addition to these weak labels, we incorporate Overture~\cite{OvertureMapsFoundation} building footprints—derived largely from OpenStreetMap—as an \textit{input prior} rather than supervision. We use held-out datasets (e.g., SpaceNet7~\cite{vanettenMultiTemporalUrbanDevelopment2021}) for validation and cross-dataset evaluation.

\paragraph{Model and post-processing.}
We train a multi-task U-Net~\cite{ronnebergerUNetConvolutionalNetworks2015} with an ImageNet-pretrained Efficient\-Net-B6 encoder to jointly predict building density and height. The model takes a 4-channel input consisting of PlanetScope RGB imagery concatenated with an Overture~\cite{OvertureMapsFoundation} building-density prior. We aggregate quarterly predictions using a rolling temporal window with Planet usable-data masks, and we apply physical masks to suppress false positives over water bodies and regions with extreme elevation. Full architectural, training, and post-processing details are provided in~\cite{glazer2025tempo}.

\subsection*{Population Estimation} We first derive from the Global Human Settlement Layer (GHSL) GHS-BUILT-V R2023A dataset~\cite{GHS_BUILT_V_R2023A, pesaresi2024advances} estimates describing the proportion of built-up volume allocated to dominant residential uses by dividing the difference between total volume and non-residential volume layers by total volume. To produce quarterly estimates that align with the building density and height layers from TEMPO, we linearly interpolate between the 2020 and 2025 time points estimated by GHSL, with both assigned to the first quarter of their respective years. Where pixels have zero building volume in GHSL and non-zero building volume from TEMPO, we assign the residential proportion to 100\%. We then reconstruct built residential volume by quarter as the product of TEMPO building height, TEMPO building density, and GHSL residential proportion, after first resampling all datasets to a 40\,m-resolution World Cylindrical Equal Area projection (ESRI:54034) using average resampling. We use national border geometries from the Fieldmaps Humanitarian geoBoundaries dataset~\cite{fieldmaps} for each Early Warnings for All location to mask the built residential volume surface, and then use the Q2 2024 time point from the United Nations World Population Prospects 2024~\cite{unwpp2024} to dasymetrically map, or spatially disaggregate, national-level populations. Details on validation and sensitivity analyses can be found in the Supplementary Information (Supplementary Figures \ref{fig:ewa_fit_scatter} and \ref{fig:puerto_rico_skill}).

\subsection*{Coverage and Connectivity}
The United Nations' International Telecommunication Union (ITU) publishes country-level statistics reported by National Regulatory Authorities (NRAs) that we use to derive the worldwide figure of 173 million people beyond mobile network coverage~\cite{itu_datahub, itu2024connectivity}.

We intersect the 100\,m resolution population density dataset against ten fixed broadband and mobile (cellular) datasets used in the ITU Disaster Connectivity Map (DCM)~\cite{itu_dcm}. The fixed broadband connectivity datasets include Ookla and Speedchecker historic and on-demand measurement campaigns. The ITU does not publish cellular coverage maps, but the DCM uses several proprietary, restricted, and open-source coverage maps which we have updated with connectivity measurement datasets that can reveal previously undocumented fixed and mobile broadband coverage areas. These input datasets are aggregated into combined map layers to a spatial resolution of 100\,m, in a way that cannot be decompiled to the original sources. All data are loaded into a PostgreSQL database (with PostGIS spatial extension) and SQL scripts are used to perform the spatial intersection of these datasets. We calculate the covered and uncovered population for each country, as well as the 2G, 3G, 4G, 5G, and 3G+ coverage where input data for that country allows. 

The cellular coverage datasets used include historic coverage maps published by the GSM Association (GSMA) and Collins Bartholomew~\cite{gsma_collins}, OpenCellID, cell site locations, and cellular coverage maps published by Mobile Network Operators (MNOs). The GSMA Collins Bartholomew coverage maps are sourced directly from MNOs around the world. OpenCellID is an open-source database of cell tower locations, updated by mobile end users submitting connectivity data to the OpenCellID database. For cell site locations provided by MNOs and National Regulatory Authorities (NRAs), we compute high-resolution cellular coverage maps using a Mobile Coverage Platform subsystem of the ITU DCM developed and maintained by Masae Analytics and CloudRF. Predicted cellular coverage is modeled using the radio bearer (2G/3G/4G/5G), antenna model, propagation model, transmitted power, radio frequency, terrain, landscape, and climate type, with coverage extent defined by a received signal strength of at least $-95$\,dBm for 2G, $-97$\,dBm for 3G, $-105$\,dBm for 4G, and $-105$\,dBm for 5G. In several cases, we have also digitized more up-to-date cellular coverage maps published by MNOs in order to update the historic coverage maps. The cellular coverage maps only show where a mobile signal is available; there is no indication of whether or not people are using it. 

The connectivity datasets used are crowd-sourced Quality of Service (QoS) measurements provided by several providers which receive measurements submitted by end users, including Meta, netBravo, Ookla, and Speedchecker historic and on-demand measurement campaigns. These connectivity measurements have been submitted anonymously by end users that have granted privacy permissions using a variety of mobile applications including users of the Ookla Speedtest, Facebook, and hundreds of other undisclosed mobile applications into which the Speedchecker SDK is embedded. For this study we commissioned new measurement campaigns for the 24 Early Warnings for All (EW4All) economies for which we did not have complete baseline connectivity data, comprising 18 economies from Meta and 13 economies from Speedchecker (with 7 economies covered by both). The connectivity datasets do show where people have accessed broadband fixed or mobile networks, aggregated to grid cells with a spatial resolution of 100\,m.

\subsection*{Geospatial Harmonization}

All raster datasets are resampled to a 100\,m spatial resolution using bilinear interpolation for continuous variables and nearest-neighbor for categorical data. Grids are aligned to country boundaries using the Fieldmaps Humanitarian geoBoundaries dataset~\cite{fieldmaps}.

For most economies, raster alignment is conducted using the Web Mercator projection (EPSG:3857). For the Pacific Island nations of Fiji (FJI), Tonga (TON), Kiribati (KIR), and Vanuatu (VUT), we project to EPSG:3832 to account for the dateline.

\subsection*{Distance to Nearest Covered Location}

To quantify spatial isolation from network infrastructure, we calculate the distribution of distances from each population grid cell beyond coverage to the nearest covered location.

First, we apply a Euclidean distance transform to the binary coverage raster to compute the distance (in meters) from each pixel to the nearest covered pixel. For each population raster, we extract population-weighted histograms of these distances (one for each population layer), binning values in 1\,km increments. The resulting histograms represent the fraction of the population beyond coverage as a function of proximity to the network edge.

The assumption of a hard 100\,m resolution mask to define coverage does not reflect the true spatial variability in signal strength, coverage edge effects, or population-level access heterogeneity. For instance a particular location at the boundary of what our coverage raster classifies as ``covered'' in practice may have intermittent or degraded service. Even the weather at a location at any given moment may play a large role in whether a mobile signal is available there. There is inherent spatial uncertainty in what locations have mobile coverage. To account for this, we implemented a spatial buffering routine using a $3\times3$ convolution to perturb the mobile coverage boundary, generating a range of plausible coverage edge assumptions.

\subsection*{Cell Site Placement Optimization}

To quantify how coverage gaps can be closed with new infrastructure investments, we solve a constrained facility-location problem, the Maximal Covering Location Problem (MCLP), on the same 100\,m rasters used throughout the analysis. Here our objective is to select $n$ new sites --- locations for a new cell tower (base station) --- that maximize the population newly covered by service, for an assumed coverage radius and siting constraints.

\paragraph{Problem formulation.}
Let \(\mathcal{P}\) denote the set of all pixels, with population \(p_i \ge 0\) at pixel \(i \in \mathcal{P}\), and let \(m_i \in \{0,1\}\) indicate whether pixel \(i\) is currently covered (\(m_i=1\)) or beyond coverage (\(m_i=0\)). We define a set of \textit{target} pixels \(\mathcal{T} \subseteq \mathcal{P}\) (typically population cells beyond coverage), and a set of feasible \textit{candidate} site locations \(\mathcal{C} \subseteq \mathcal{P}\) (defined by siting constraints). For a coverage radius \(K\) (meters) and Euclidean pixel-center distance \(d(i,j)\), the neighborhood covered by placing a site at \(j\) is
\[
N_j = \{ i \in \mathcal{T} : d(i,j) \le K \}.
\]
The Maximal Covering Location Problem (MCLP)~\cite{church1974maximal} can be written as the integer program
\begin{align}
\max_{x,y}\quad & \sum_{i \in \mathcal{T}} p_i\, y_i \\
\text{s.t.}\quad
& y_i \le \sum_{j \in \mathcal{C}:\ i \in N_j} x_j \quad \forall i \in \mathcal{T} \\
& \sum_{j \in \mathcal{C}} x_j \le n \\
& x_j \in \{0,1\}\ \forall j \in \mathcal{C}, \qquad y_i \in \{0,1\}\ \forall i \in \mathcal{T}.
\end{align}
Here, \(x_j\) indicates whether a site is placed at \(j\), and \(y_i\) indicates whether target pixel \(i\) is covered by at least one selected site. This problem is NP-hard, and exact solvers are intractable at national raster scale.

\paragraph{Constraints.}
We set \(\mathcal{T}\) to include all cells beyond coverage and \(\mathcal{C}\) to include any cell for simple illustration purposes. We note that common choices for \(\mathcal{C}\) include: \textit{backhaul feasibility} constraints, where candidate sites must be within a buffer of radius \(B\) (e.g., 2--10\,km) of existing network infrastructure (or known fiber/microwave routes); \textit{access/buildability} constraints which exclude features like water bodies, steep slopes, and protected areas; and/or \textit{spacing} constraints that enforce a minimum separation \(S\) between newly placed sites. See~\cite{farahani2012covering} for a further discussion on general constraints in covering problems.

\paragraph{Greedy approximation with convolution.}
Because \(\mathcal{P}\) contains millions of pixels ($>100$ million in Madagascar), we use a greedy approximation algorithm~\cite{hochbaum1997approx}. At each step \(t=1,\dots,n\), we select the candidate location that maximizes the marginal increase in newly-covered population. We can find this efficiently by convolving the current uncovered population layer with a binary disk kernel of radius $K$ (zero padding to a ``same'' output dimension) then taking the location with maximal activation. This operation can be performed in parallel on GPUs with the standard convolution (i.e. correlation) implementation in deep learning software libraries.

The greedy algorithm provides an efficient approximation and is guaranteed to achieve at least a \((1-1/e)\) fraction of the optimum for submodular maximization under cardinality constraints~\cite{nemhauser1978analysis, hochbaum1997approx}. We set the coverage radius to $K = 20\,\mathrm{km}$, corresponding to the assumed coverage radius for a 2G base station. We emphasize that our implementation assumes an idealized coverage disk --- realistic deployment must account for terrain, RF propagation characteristics, antenna specifications, spectrum availability, interference, and backhaul infrastructure. We therefore use the optimization outputs as a planning-level indicator of where small numbers of constrained expansions could yield the largest gains in population coverage, rather than an actual deployment plan.

\subsection*{Model Validation}

\begin{figure}
    \centering
    \includegraphics[width=0.9\linewidth]{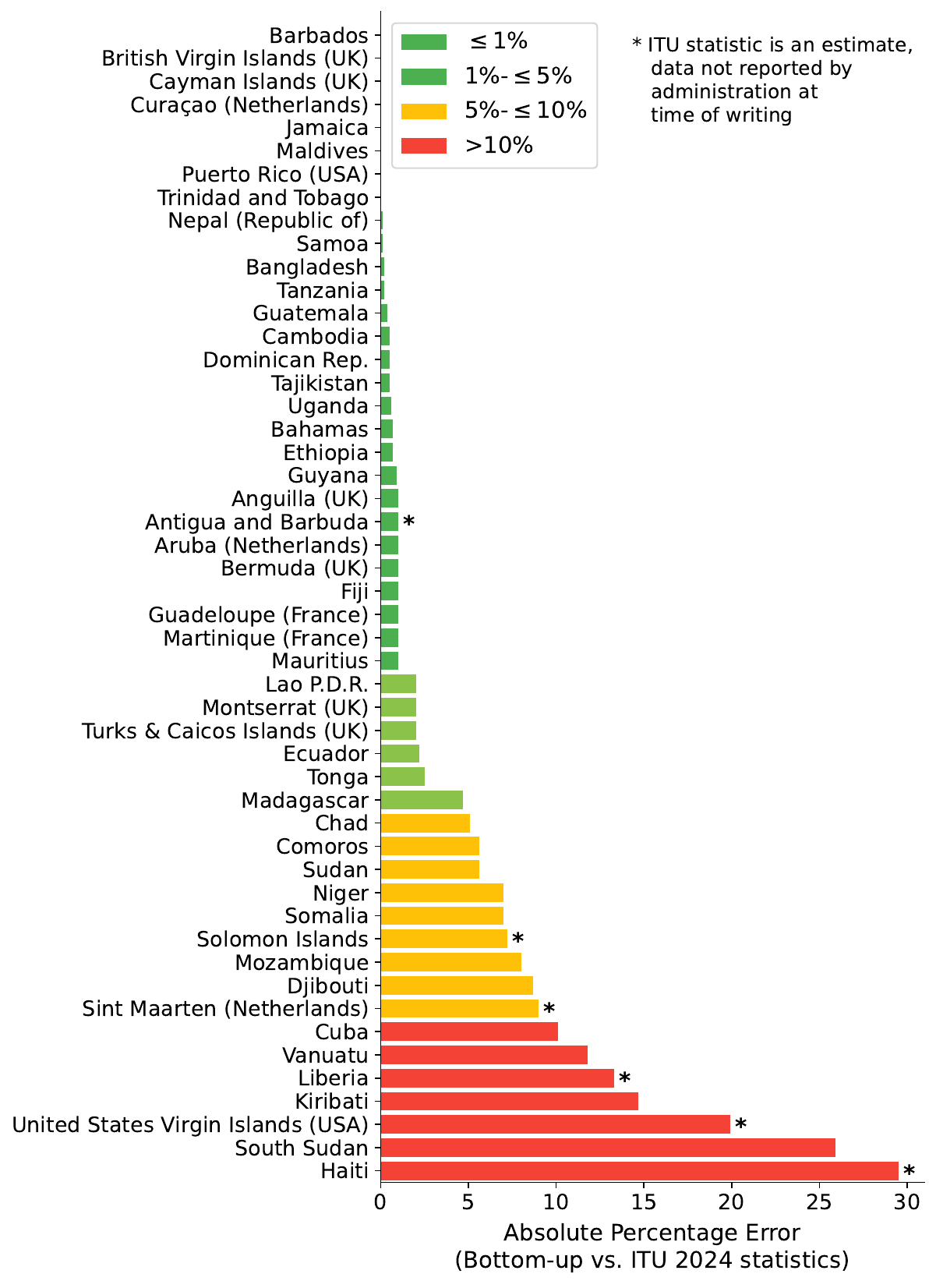}
    \caption{Absolute percentage error in counts of population beyond coverage between our \textit{bottom-up} approach and ITU official statistics for  50 economies. Bar color indicates error magnitude: 28 economies have less than a 1\% error, 6 economies have between a 1\% and 5\% error, 9 economies have between a 5\% and 10\% error, and 7 economies have a greater than 10\% error. In three out of the seven economies with a $> 10\%$ error we are comparing our bottom-up estimates to outdated ITU statistical estimates as no country level statistics have been reported.}
    \label{fig:per_country_errors}
\end{figure}

To validate our bottom-up mapping methodology at national scale, Figure \ref{fig:per_country_errors} shows a comparison of our bottom-up approach to the previously reported values from the ITU. This validation tests the full methodology pipeline by comparing our final estimates of the population beyond coverage --- derived from our integrated population and coverage maps --- against official country-level statistics reported by the ITU. In 34 of the 50 economies, the difference between our mapped population beyond coverage and the official figure is under 5\%, with an average difference of 2.9\% over all economies. In the countries with larger discrepancies, we find that the gap arises primarily from outdated or differently defined ITU estimates rather than systematic methodology error. For example, in Haiti, the United States Virgin Islands, and Liberia our estimates differ from ITU statistics by 29.5\%, 19.9\%, and 13.3\% respectively; however, those statistics themselves are estimates made by the ITU due to the lack of official country-level reports. The aggregate gap between our 12.9 million estimate and the 35.1 million implied by national statistics is derived by applying ITU country-level population coverage percentages to national population totals; the difference reflects more precise spatial accounting rather than a methodological inconsistency.

\section*{Data Availability}
We release two derived data products alongside our code at \url{https://github.com/microsoft/connectivity-coldspots/}. The first gives the total population and the number of people living in connectivity coldspots for each of the 50 economies at the admin 0, 1 and 2 levels, using the Fieldmaps Humanitarian geoBoundaries~\cite{fieldmaps}. The second is the set of 100\,m gridded layers --- population, coverage by any network, fixed broadband, 2G, 3G, 4G and 5G, population in connectivity coldspots, and distance to the nearest covered location --- for five admin 2 areas with a mixture of covered and uncovered populations: Taisha (Ecuador), Mombin Crochu (Haiti), Pariang (South Sudan), South Santo (Vanuatu) and Maintirano (Madagascar). These gridded layers are released without georeferencing information. The fixed and mobile coverage and connectivity datasets underlying this study are proprietary or restricted and cannot be redistributed.

\section*{Code Availability}
The code used to map connectivity coldspots, analyse their distance to existing networks and exposure to cyclones, optimize cell tower placement, and produce the figures and released data products is available at \url{https://github.com/microsoft/connectivity-coldspots/}. The building density and height model used for the population estimates is available at \url{https://github.com/microsoft/buildings}~\cite{glazer2025tempo}.

\section*{Disclaimer}
The designations employed and the presentation of the material in this publication do not imply the expression of any opinion whatsoever on the part of ITU, Microsoft AI for Good Lab, IHME and Planet concerning the legal status of any country, territory, city or area or of its authorities, or concerning the delimitation of its frontiers or boundaries. Dotted and dashed lines on maps represent approximate border lines for which there may not yet be full agreement.

The ideas and opinions expressed in this publication are those of the authors; they do not necessarily reflect those of ITU, Microsoft AI for Good Research Lab, IHME and Planet nor of ITU's respective Member States. The reference to specific companies, products or services does not imply that they are endorsed or recommended by ITU, Microsoft AI for Good Research Lab, IHME and Planet in preference to others of a similar nature that are not mentioned. Errors and omissions excepted, the names of proprietary products are distinguished by initial capital letters.

All reasonable precautions have been taken by ITU, Microsoft AI for Good Research Lab, IHME and Planet to verify the information contained in this publication. However, the published material is being distributed without warranty of any kind, either expressed or implied. The responsibility for the interpretation and use of the material lies with the reader. In no event shall ITU, Microsoft AI for Good Research Lab, IHME and Planet be liable for damages arising from its use.

\bibliographystyle{unsrtnat}
\bibliography{references}

\appendix

\setcounter{table}{0}
\renewcommand{\thetable}{S\arabic{table}}
\setcounter{figure}{0}
\renewcommand{\thefigure}{S\arabic{figure}}

\begin{table}
\centering
\resizebox{0.67\textwidth}{!}{%
\begin{tabular}{@{}cccc@{}}
\toprule
\begin{tabular}[c]{@{}c@{}}Country\\ Code\end{tabular} &
  \begin{tabular}[c]{@{}c@{}}Total Population\\ (Q2 2024)\end{tabular} &
  \begin{tabular}[c]{@{}c@{}}Proportion\\ Beyond Coverage\end{tabular} &
  \begin{tabular}[c]{@{}c@{}}Proportion Beyond Coverage\\ $\leq 5$\,km from Network Edge\end{tabular} \\ \midrule
ABW & 108,078     & 0.0\%    & - \\
AIA & 14,601      & $<$0.1\% & - \\
ATG & 93,783      & $<$0.1\% & - \\
BGD & 173,565,289 & $<$0.1\% & 86\% \\
BHS & 401,356     & 0.3\%    & 91\% \\
BMU & 64,639      & 0.0\%    & - \\
BRB & 282,476     & 0.0\%    & - \\
COM & 866,634     & 0.4\%    & 100\% \\
CUB & 10,979,923  & 2.4\%    & 80\% \\
CUW & 185,494     & 0.0\%    & - \\
CYM & 74,468      & $<$0.1\% & - \\
DJI & 1,168,737   & 1.3\%    & 40\% \\
DOM & 11,428,188  & $<$0.1\% & 88\% \\
ECU & 18,135,903  & 0.8\%    & 94\% \\
ETH & 132,061,284 & 0.1\%    & 64\% \\
FJI & 928,862     & 7.0\%    & 22\% \\
GLP & 375,154     & 0.0\%    & - \\
GTM & 18,406,905  & 0.4\%    & 95\% \\
GUY & 833,150     & 1.4\%    & 32\% \\
HTI & 11,772,638  & 0.5\%    & 100\% \\
JAM & 2,839,239   & 0.0\%    & - \\
KHM & 17,641,484  & $<$0.1\% & 74\% \\
KIR & 134,577     & 8.3\%    & 31\% \\
LAO & 7,770,778   & 1.0\%    & 63\% \\
LBR & 5,613,173   & 1.3\%    & 79\% \\
MDG & 31,965,104  & 6.8\%    & 70\% \\
MDV & 529,210     & 0.0\%    & - \\
MOZ & 34,632,627  & 4.0\%    & 63\% \\
MSR & 4,391       & 0.0\%    & - \\
MTQ & 343,220     & 0.0\%    & - \\
MUS & 1,271,274   & $<$0.1\% & 93\% \\
NER & 27,033,148  & 6.0\%    & 56\% \\
NPL & 29,652,916  & 0.1\%    & 82\% \\
PRI & 3,242,254   & $<$0.1\% & - \\
SDN & 50,449,693  & 2.8\%    & 32\% \\
SLB & 819,286     & 12.2\%   & 59\% \\
SOM & 19,010,921  & 3.0\%    & 36\% \\
SSD & 11,943,503  & 8.8\%    & 33\% \\
SXM & 43,388      & 0.0\%    & - \\
TCA & 46,539      & $<$0.1\% & - \\
TCD & 20,299,379  & 8.0\%    & 45\% \\
TJK & 10,593,578  & 0.5\%    & 70\% \\
TON & 104,185     & 3.5\%    & 15\% \\
TTO & 1,507,803   & 0.0\%    & - \\
TZA & 68,562,070  & 1.6\%    & 77\% \\
UGA & 50,016,167  & 1.4\%    & 88\% \\
VGB & 39,474      & 0.0\%    & - \\
VIR & 84,915      & 0.0\%    & - \\
VUT & 327,788     & 21.8\%   & 14\% \\
WSM & 218,043     & 0.9\%    & 100\% \\ \bottomrule
\end{tabular}%
}
\caption{Coverage Statistics by Country}
\label{tab:connectivity_summary}
\end{table}

\begin{figure}[htbp]
    \centering
    \includegraphics[width=0.85\linewidth]{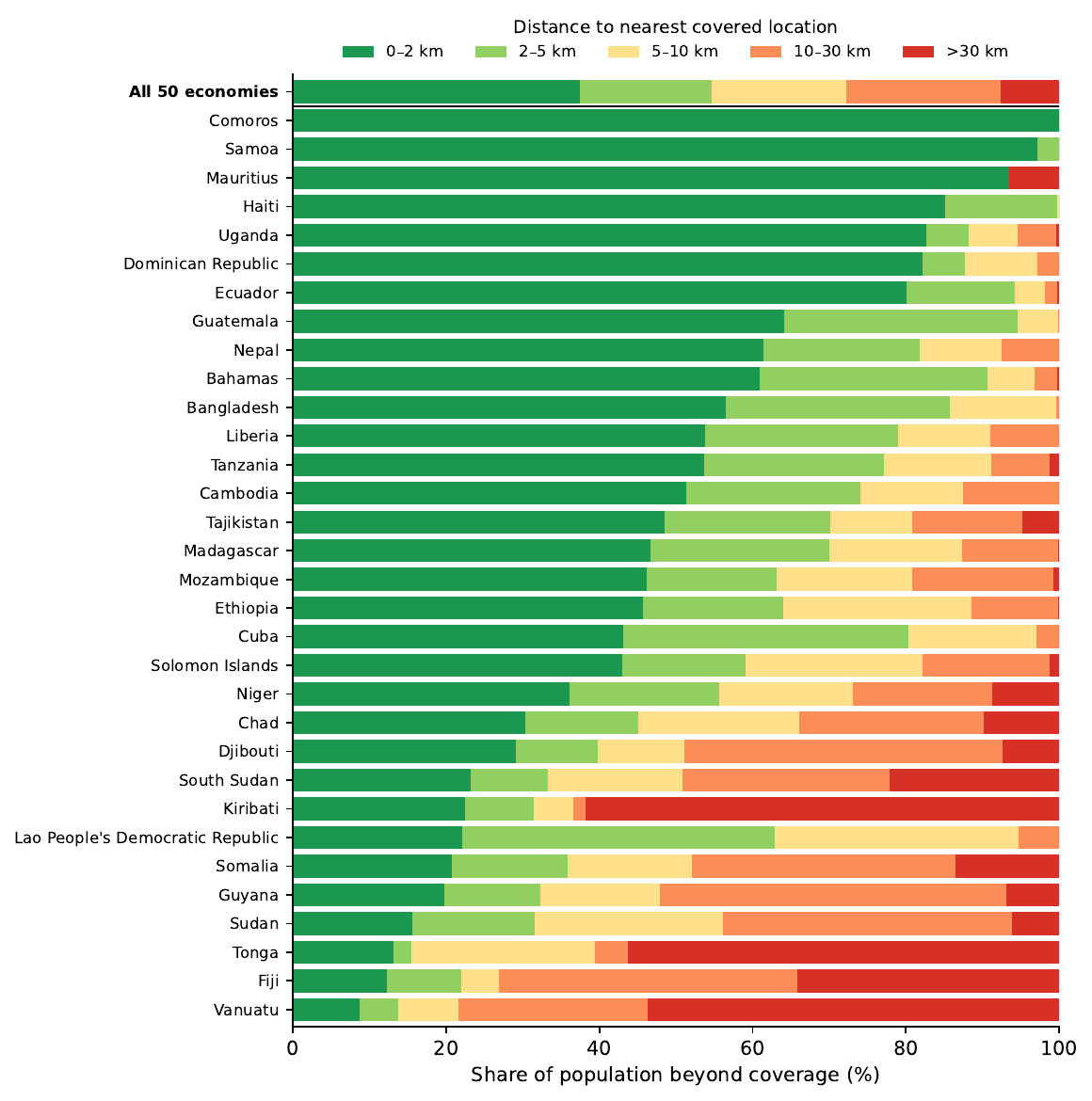}
    \caption{Distribution of the population beyond coverage by distance to the nearest covered location, in tiers of 0--2, 2--5, 5--10, 10--30 and more than 30\,km (``deep remote''), for each economy with population beyond coverage, ordered by the share within 2\,km. The top bar aggregates all 50 economies: 37\% of the population beyond coverage lives within 2\,km of coverage, 55\% within 5\,km, 72\% within 10\,km, and 8\% more than 30\,km away.}
    \label{fig:distance_tiers}
\end{figure}

\paragraph{Gridded Population Validation.} In order to assess the concordance of the gridded population with ground truth data, we compiled a validation dataset comprised of censuses 2020 or later from Early Warnings for All countries. For each census we extracted subnational population counts from the most detailed administrative level available and harmonized them into a common structure, then linked each unit to its boundary polygon using the official location code where one was published, and otherwise through a name-based crosswalk in which spelling variants and aliases were reconciled explicitly. At every level, the polygons were required to be geometrically valid and non-overlapping, and the units within each parent to be collectively exhaustive of it such that each level formed an exact tiling of the level above. These conditions were verified geometrically before the boundaries could be used. In the case where a parent boundary did not precisely match the union of its children with only minor discrepancies, the parent was reconciled to the union of the children. In all cases the boundary cartography was selected to match the definitions at the time of census enumeration. Where the census and the available boundaries differed in granularity, census subunits were aggregated to the finest level at which each unit could be matched one-to-one to a polygon rather than subdividing polygons. Administrative levels containing any unmatched units were excluded. We then confirmed that aggregations of child units matched the counts of parent units throughout the hierarchy. The resulting data therefore consisted of national down to the most detailed administrative divisions for which population counts were both available and linkable to geographic boundaries, accounting for the entire national population and spatial extent in each level. Fifteen censuses meeting these criteria were identified: Bangladesh~\cite{census_bgd2022, bound_bgd}, Dominican Republic~\cite{census_dom2022, bound_dom}, Ecuador~\cite{census_ecu2022, bound_ecu}, Jamaica~\cite{census_jam2022, bound_jam}, Kiribati~\cite{census_kir2020, bound_kir}, Liberia~\cite{census_lbr2022, bound_lbr}, Maldives~\cite{census_mdv2022, gadm41, bound_mdv_onemap}, Nepal~\cite{census_npl2021, gadm41}, Puerto Rico~\cite{census_pri2020, tigerline2020}, Tajikistan~\cite{census_tjk2020, gadm41}, Tanzania~\cite{census_tza2022, bound_tza}, Tonga~\cite{census_ton2021, bound_ton}, Uganda~\cite{census_uga2024, bound_uga}, Vanuatu~\cite{census_vut2020, bound_vut}, and U.S. Virgin Islands~\cite{census_vir2020, tigerline2020}.

To produce population estimates for comparison with the census counts, we disaggregated each country's national population using built residential volume from the first quarter of the year in which the corresponding census was conducted, resulting in a 40\,m population surface. For each unit at the most detailed administrative level available, we then used its boundary (reprojected in ESRI:54034) to mask this surface and summed the enclosed population to obtain an estimate for that unit. Estimates at the most detailed level were aggregated upward through the administrative hierarchy to produce estimates for coarser units, yielding paired gridded and census counts at every administrative level.

\begin{figure}[htbp]
    \centering
    \includegraphics[width=1.0\linewidth]{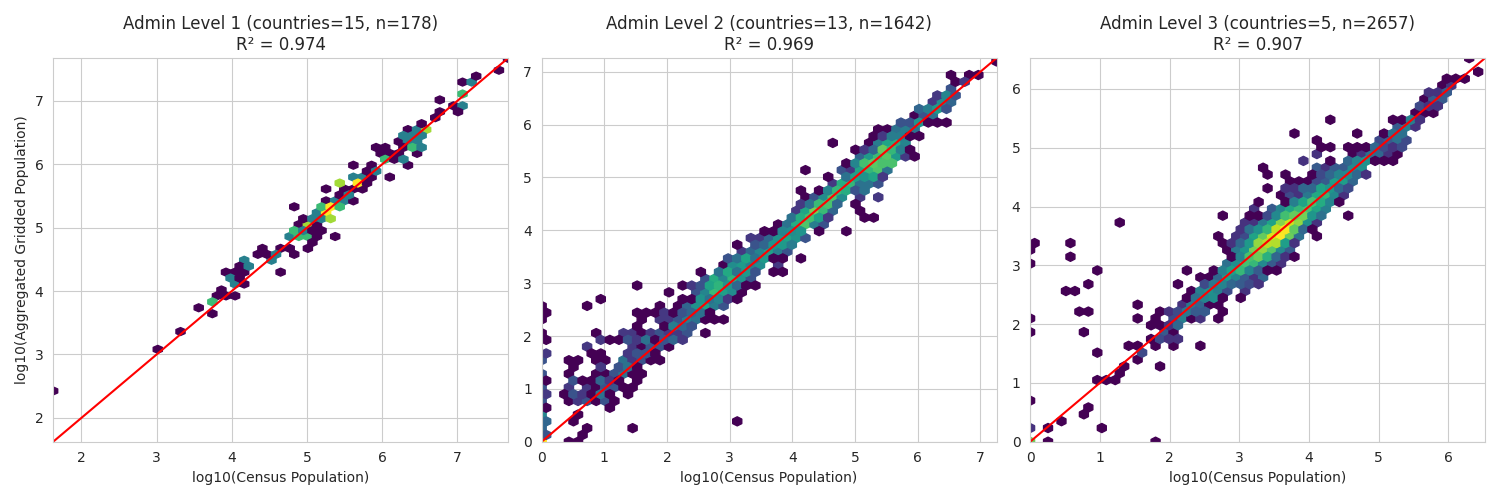}
    \caption{Comparison of census population counts to aggregates of gridded population counts by administrative level, shown using a log base 10 scale. Hexagonal pixels are shaded to represent density, with purple hexagons representing few data points and yellow hexagons representing many. Includes Early Warnings for All countries with 2020-round censuses linked to administrative boundaries.}
    \label{fig:ewa_fit_scatter}
\end{figure}

Figure \ref{fig:ewa_fit_scatter} compares census counts to gridded population at each administrative unit available for level 1 (major subdivisions such as states), level 2 (further subdivisions such as counties), and level 3 detail (municipalities or neighborhoods). At all administrative levels shown, measured on $\log_{10}$-transformed counts, the $R^2$ is above 0.9. Census data from Puerto Rico includes even greater detail, down to administrative level 5 (over 40 thousand units, median population of 42); even at this resolution, the gridded population retains an $R^2$ of 0.63.

\begin{figure}[htbp]
    \centering
    \includegraphics[width=1.0\linewidth]{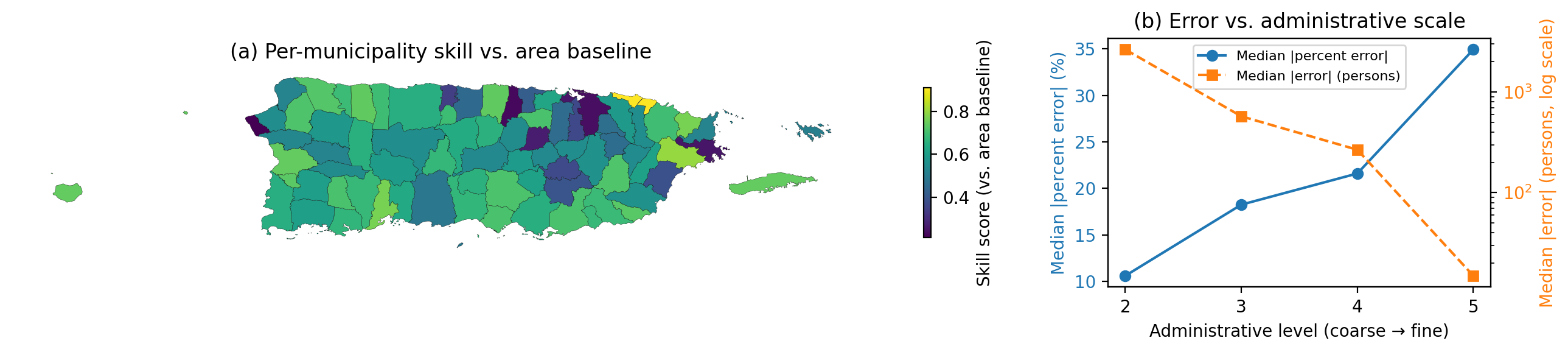}
    \caption{Gridded-population skill, Puerto Rico. \textbf{(a)} Skill relative to an area-weighted baseline for each of the 78 municipalities, evaluated across administrative level 5 (census blocks): the baseline distributes each municipality's census total across its blocks in proportion to land area, and skill is one minus the ratio of model to baseline RMSE. \textbf{(b)} Median absolute percent error (left axis) and median absolute error in persons (right axis, log scale) by administrative level.}
    \label{fig:puerto_rico_skill}
\end{figure}

Figure \ref{fig:puerto_rico_skill} examines the results at Puerto Rico's administrative level 5. At this scale we assessed skill relative to an area-weighted baseline, produced by distributing each municipality's (administrative level 2) census total across its level 5 units in proportion to area. Skill was defined as one minus the ratio of the root-mean-square error (RMSE) of the aggregated population surface compared to the baseline's RMSE, so that one indicates perfect prediction, zero no improvement over the baseline, and negative values indicate worse performance. The comparison is deliberately unfavorable to the estimates, whose level 5 results come from disaggregating a single national total, whereas the baseline starts with each municipality's true census total. Even so, the gridded population improves on the baseline in all 78 of Puerto Rico's municipalities, with a median skill of 0.61 and skill above 0.5 in 78\% of them (panel a). Relative error at the highest resolution is dominated by small denominators and predictably shrinks with coarser, more populous units, as median absolute percent error falls from roughly 35\% at level 5 to 11\% at level 2. However, in absolute terms the errors remain small even at level 5 with a median absolute error of 15 residents across level-5 units, and 66\% of units having an error of less than 25 people (panel b).

\paragraph{Gridded Population Sensitivity Analysis.} We conducted a sensitivity analysis to determine what predictive power might be gained in disaggregating national populations by adding explanatory features beyond built residential volume. To assess this, we used administrative level 5 (block group or neighborhood-level, typically fewer than 50 people) population counts with linked boundary definitions from the 2020 census round in the United States and Mexico to train a model of occupancy rate – defined as people per built residential volume in an administrative unit. Administrative unit built residential volume was produced by taking the overlay of pixel boundaries and highly-detailed census boundaries and then aggregating the area-weighted total built residential volume from the first quarter 2020 time point in each census unit. We used linear regression with natural log occupancy rate as the dependent variable to test features including nighttime lights~\cite{viirs} and convolutions of built residential volume at radii ranging from 100\,m to 10\,km. We then predicted occupancy rate at the 40\,m resolution and multiplied those predictions by the built residential volume to produce the surface with which to dasymetrically map national populations, then aggregated the pixel maps to the administrative level 5 boundaries to assess model performance. Importantly, this framework still constrains population to pixels with buildings. The improvement in $R^2$ across in-sample locations is less than 0.006, and across administrative level 3 units in the validation dataset described in the previous section the inclusion of these features actually degrades performance, reducing $R^2$ by 0.01.

\begin{figure}
    \centering
    \includegraphics[width=0.5\linewidth]{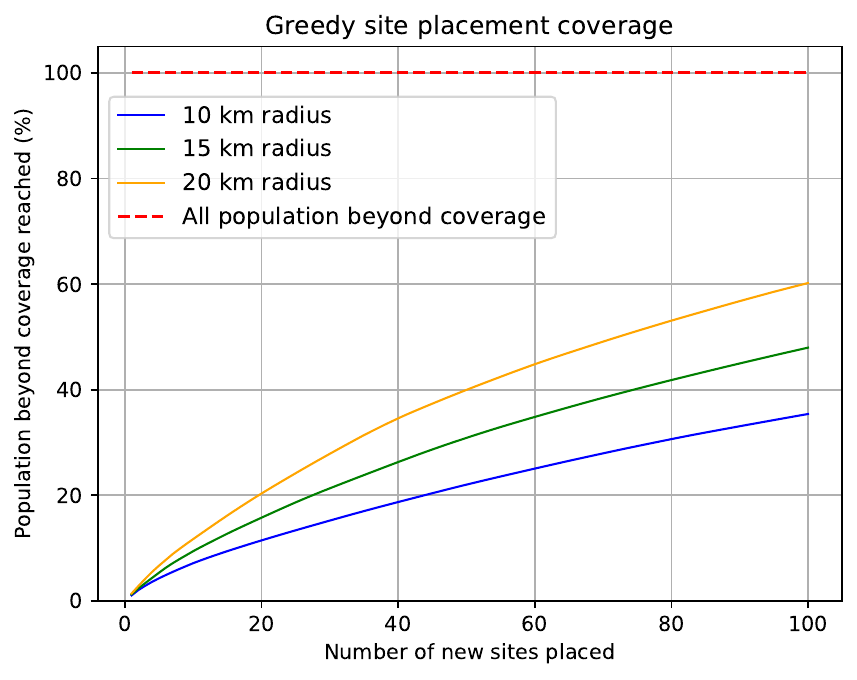}
    \caption{Cumulative share of Madagascar's population beyond coverage that is brought within coverage by greedy site placement. Each curve shows the share reached as a function of the number of new sites placed, under service radii of 10\,km (blue), 15\,km (green), and 20\,km (orange). The dashed red line marks the total population initially beyond coverage (100\%). All three scenarios exhibit diminishing returns: the first sites cover disproportionately more people, as the algorithm prioritizes high-density areas beyond coverage near the existing network frontier.}
    \label{fig:greedy_coverage}
\end{figure}

\paragraph{Countries Without Baseline Connectivity Data.}
For 24 Early Warnings for All econ\-o\-mies, incomplete baseline connectivity measurement data were available, and new measurement campaigns were commissioned (with 7 economies covered by both providers). Meta provided crowd-sourced connectivity measurements for 18 economies: Antigua and Barbuda, Barbados, Chad, Comoros, Dominican Republic, Ecuador, Guatemala, Guyana, Kiribati, Liberia, Madagascar, Maldives, Mauritius, Mozambique, Niger, Samoa, Solomon Islands, Tajikistan. Speedchecker provided on-demand measurement campaigns for 13 economies: Djibouti, Ethiopia, Guyana, Haiti, Liberia, Madagascar, Maldives, Mozambique, Niger, Somalia, South Sudan, Tajikistan, Uganda.

\end{document}